\documentclass[11pt,a4paper]{article}
\usepackage[margin=2.5cm]{geometry}
\usepackage[T1]{fontenc}
\usepackage{lmodern}
\usepackage{amsmath,amssymb}
\usepackage{graphicx}
\usepackage{booktabs}
\usepackage[round,authoryear]{natbib}
\usepackage[hidelinks]{hyperref}
\usepackage{xcolor}
\usepackage{caption}
\graphicspath{{figures/}}

\newcommand{\bHi}{0.120}
\newcommand{\bLo}{0.010}

\newcommand{\bstarLargeRaw}{0.008}
\newcommand{\bstarSmall}{0.152}
\newcommand{\bstarSmallFisher}{0.160}
\newcommand{\bstarSmallRaw}{0.080}
\newcommand{\capB}{60}

\newcommand{\capDemLSmax}{0.57}

\newcommand{\capDemNSlargeFull}{61}
\newcommand{\capDemNSsmallFull}{14.5}

\newcommand{\capDemSLmax}{2.4}

\newcommand{\capErrNSlarge}{-1.9}
\newcommand{\capErrSL}{-0.14}
\newcommand{\capGap}{1.2}
\newcommand{\capR}{0.80}
\newcommand{\capRelLS}{3.9}
\newcommand{\capRelSL}{3.9}
\newcommand{\capWmax}{0.75}
\newcommand{\costLS}{153.3}
\newcommand{\costLSsd}{20.9}
\newcommand{\costSL}{-63.2}
\newcommand{\costSLsd}{13.7}
\newcommand{\dfaLen}{100}
\newcommand{\dfaModelLarge}{0.23}
\newcommand{\dfaModelLargeLong}{0.31}
\newcommand{\dfaModelSmall}{0.34}
\newcommand{\dfaModelSmallLong}{0.47}
\newcommand{\dfaWhite}{0.44}
\newcommand{\dfaWhiteSD}{0.22}
\newcommand{\disCostCV}{0.30}
\newcommand{\disTauCV}{0.22}
\newcommand{\disTauCost}{0.96}
\newcommand{\dlErrInf}{0.3}
\newcommand{\dlErrZero}{4.8}
\newcommand{\dlRTInf}{154}
\newcommand{\dlRTZero}{54}
\newcommand{\dtcVal}{25}
\newcommand{\empCostSL}{50}
\newcommand{\empErrLS}{0.08}
\newcommand{\empErrSL}{-3.9}
\newcommand{\errLS}{0.35}
\newcommand{\errLSsd}{0.53}
\newcommand{\errNoneTwoSwitch}{1.01}
\newcommand{\errSL}{-19.3}
\newcommand{\errSLsd}{1.3}
\newcommand{\indCostSD}{65}
\newcommand{\lamFit}{0.40}
\newcommand{\nEightyFifty}{30}
\newcommand{\nEightyFortyOne}{45}
\newcommand{\nEightyThirty}{85}
\newcommand{\nMain}{100}
\newcommand{\nactOne}{21}
\newcommand{\rDfaCostModel}{-0.04}
\newcommand{\rTauCost}{0.91}
\newcommand{\ratioMax}{0.58}
\newcommand{\ratioMin}{0.20}
\newcommand{\ratioSix}{0.42}
\newcommand{\ratioThirty}{0.44}
\newcommand{\ratioThree}{0.32}
\newcommand{\recErrFour}{0.2}
\newcommand{\recErrOne}{-24.5}
\newcommand{\recErrThree}{-2.0}
\newcommand{\recErrTwo}{-15.9}
\newcommand{\recRTone}{831}
\newcommand{\recRTtwo}{686}
\newcommand{\ridgeA}{0.0106}
\newcommand{\ridgeB}{0.219}
\newcommand{\ridgeN}{4.07}
\newcommand{\ridgeRsq}{0.96}
\newcommand{\ridgeRsqStab}{0.90}
\newcommand{\rlEmpFive}{135}
\newcommand{\rlEmpFour}{228}
\newcommand{\rlEmpOne}{-57}
\newcommand{\rlEmpThree}{91}
\newcommand{\rlEmpTwo}{88}
\newcommand{\rlFive}{175}
\newcommand{\rlFour}{182}
\newcommand{\rlOne}{46}

\newcommand{\rlSlopeSL}{-3.9}
\newcommand{\rlThree}{174}
\newcommand{\rlTwo}{105}
\newcommand{\robDemLSmax}{1.01}
\newcommand{\robDemLSmin}{-0.09}
\newcommand{\robDemSLmax}{2.4}
\newcommand{\robDemSLmin}{0.5}

\newcommand{\robErrSLabs}{0.31}
\newcommand{\robNShi}{-0.3}
\newcommand{\robNSlo}{-1.8}
\newcommand{\robRelLShi}{6.9}
\newcommand{\robRelSLhi}{4.0}
\newcommand{\robSLhi}{0.04}
\newcommand{\robSLlo}{0.31}
\newcommand{\robWhi}{0.95}
\newcommand{\sensELmax}{1.24}
\newcommand{\sensESmax}{-11.3}
\newcommand{\sensESmin}{-22.9}

\newcommand{\sensSLmax}{-34}
\newcommand{\sensSLmin}{-103}
\newcommand{\sensTauDouble}{297}
\newcommand{\sensTauHalf}{74}
\newcommand{\sensThetaDouble}{149}
\newcommand{\sensThetaHalf}{153}
\newcommand{\sgFit}{0.09}
\newcommand{\snrLS}{9.1}
\newcommand{\snrSL}{0.80}
\newcommand{\spriorVal}{0.20}
\newcommand{\suppHiHi}{4}
\newcommand{\suppHiLo}{1}
\newcommand{\suppLoHi}{40}
\newcommand{\suppLoLo}{11}
\newcommand{\suppMidHi}{15}
\newcommand{\suppMidLo}{4}
\newcommand{\tauFit}{197}
\newcommand{\thetaVal}{150}
\newcommand{\trajCycLS}{9.1}
\newcommand{\trajCycSL}{1.0}
\newcommand{\trajStartLS}{0.011}
\newcommand{\trajStartSL}{0.103}
\newcommand{\tzeroL}{1075}
\newcommand{\tzeroS}{568}

\title{Regulating the inhibition parameter: a two-timescale control model of numerosity range switching}
\author{Mrinmayi Banginwar$^{1}$ and Rakesh Sengupta$^{1,*}$\\[4pt]
\small $^{1}$Computational Cognition Laboratory, School of Interwoven Arts and Sciences,\\
\small Krea University, Sri City 517646, Andhra Pradesh, India\\
\small $^{*}$Corresponding author: \texttt{qg.rakesh@gmail.com}}
\date{}

\begin{document}
\maketitle

\begin{abstract}
How can one neural network both subitize small sets and estimate large ones? In a recurrent on-centre off-surround network, the answer lies in lateral inhibition: strong inhibition gives a precise code for small numbers, weak inhibition a coarse code for large ones. This account predicted, and behavioural work confirmed, an asymmetric cost of switching between ranges: a small display after large ones takes about 150~ms longer, whereas a large display after small ones is underestimated but not slowed. Yet no version of the model has said how inhibition is adjusted, so none could produce a switch cost.

We treat inhibition as a quantity the brain must regulate. Mapping the network's response, we find that the inhibition giving the most sensitive code falls smoothly with numerosity and stays at a roughly constant fraction of the point where the network becomes unstable. We then let inhibition be tuned within each trial by noisy trial-and-error on that sensitivity, and nudged between trials by the numbers just seen. The key result is geometric: when inhibition is too low for a small display, the error is easy to detect and is corrected, which takes time; when it is too high for a large display, the error is invisible and goes uncorrected, which costs accuracy instead. With two parameters fitted, the model reproduces the time cost, its rapid recovery and its growth with the length of the preceding run. It also fails in instructive ways: it predicts that small-to-large switches are faster, not slower, and it overstates the underestimation.

Finally, we compare the model with capacity-limited accounts of number perception. These explain much of the psychophysics but carry nothing over between trials; even when given a memory of recent numbers, they place the extra processing on the wrong switch. We propose two experiments that can tell the accounts apart. All code is provided.

\medskip
\noindent\textbf{Keywords:} numerosity perception; recurrent neural network; lateral inhibition; subitizing; switch cost; adaptive control
\end{abstract}

\section{Introduction}

Visual enumeration is behaviourally discontinuous. Within the subitizing range of roughly one to four items, enumeration is fast, accurate and confident; beyond it, responses become slower and more variable, and their variability grows in proportion to numerosity \citep{kaufman1949,whalen1999,revkin2008}. Whether the discontinuity reflects two mechanisms or one has been debated for decades \citep{trick1994,feigenson2004,burr2010,piazza2011}.

\paragraph{One mechanism or two?}
The case for two mechanisms rests on dissociations. Accuracy, confidence and the reaction-time slope all change abruptly near four items \citep{kaufman1949,trick1994}. Subitizing has been attributed to a limited-capacity individuation or indexing stage that tracks a handful of objects in parallel \citep{trick1994,piazza2011}, and estimation to an approximate magnitude system shared with infants and other animals \citep{feigenson2004}. Attentional load impairs subitizing far more than estimation \citep{burr2010}, which suggests that the two ranges draw on different resources. Most directly, when small and large sets are matched for discrimination difficulty, naming precision over one to four items is far higher than Weber's law, extrapolated from larger numerosities, would allow; \citet{revkin2008} took this as evidence against a single estimation system. The opposing tradition holds that subitizing is the same preverbal magnitude process applied to small numerosities, whose outputs are mapped rapidly onto number words \citep{gallistel1992,whalen1999}. Neither line of evidence is decisive, because both assume that a single mechanism must have a single operating point. A violation of Weber's law across ranges does not imply a dissociation in mechanism if one mechanism can occupy two operating regimes with different precision. That is the possibility this paper develops.

\paragraph{Capacity-limited accounts.}
The single-mechanism view has recently been given a normative form. \citet{cheyette2020} showed that an efficient code for number, using a limited number of bits and a prior favouring small numbers, is exact for small sets and approximate for large ones. \citet{cheyette2024} moved the limit upstream: an observer that optimally encodes the locations of objects under a bound on information reproduces subitizing, Weber's law, underestimation and the effects of exposure time, and the bound inferred from a non-numerical localization task predicts the same person's numerosity estimates. \citet{damato2025} trained variational autoencoders on dot images at encoding capacities from 50 to 5000 nats and found that estimation and discrimination improve with capacity as a power law; models of intermediate capacity matched the range of human performance, and low-capacity models underestimated large numerosities and leaned on non-numerical cues, as in developmental dyscalculia. Unsupervised generative networks of this kind were first shown to develop numerosity-sensitive units by \citet{stoianov2012}. These accounts explain the \emph{shape} of numerosity psychophysics from a capacity fixed for a given observer and exposure. They contain no state that carries from one trial to the next, and so, as published, they predict no switch costs.

\paragraph{A single network with a variable operating point.}
\citet{sengupta2014}, building on the saliency-map network of \citet{roggeman2010}, modelled enumeration with a recurrent OCOS network of self-excitatory, mutually inhibitory nodes and showed that the mean steady-state activation of that network encodes numerosity monotonically, but only over a window whose position depends on the lateral inhibition strength $\beta$. Strong inhibition yields a sparse code for small numerosities; weak inhibition yields a diffuse code for large ones. Subitizing and estimation then become two regimes of one network. The architecture has since been applied to numerosity decoding over an extended range \citep{verma2023}, to visual short-term memory \citep{knops2014}, to individuation and perceptual averaging \citep{sengupta2024his}, to time perception \citep{sengupta2024icaccs} and to the temporal structure of enumeration reaction times \citep{sengupta2027}. Its stability has been analysed with an energy-function formalism \citep{sengupta2024lncs}.

\paragraph{Neural substrate.}
The identification of the network with a parietal priority map is what makes $\beta$ more than a fitting constant. Neurons tuned to numerosity have been recorded in macaque lateral prefrontal cortex and intraparietal sulcus \citep{nieder2002,nieder2006}, and neurons in the lateral intraparietal area code numerosity monotonically \citep{roitman2007}, as the readout of the OCOS network does. In humans, the intraparietal sulcus carries numerosity-tuned responses \citep{piazza2004,piazza2007}, and numerosity preferences are laid out topographically across parietal cortex \citep{harvey2013}. The same parietal regions support enumeration, visual short-term memory and attentional selection \citep{melcher2011}. \citet{knops2014} showed that the task-specific capacity limits of enumeration and visual short-term memory are reflected in the response profile of posterior parietal cortex, and reproduced them with a saliency-map network in which the level of mutual inhibition sets both the capacity limit and the task-dependent precision; capacity limits have likewise been derived from inhibitory interactions in a parietal saliency map by \citet{roggeman2010}. If the network is such a map, $\beta$ is the gain of a competitive interaction with an identified anatomical locus, and its regulation is in principle measurable.

\paragraph{The switch-cost asymmetry.}
If one network must retune $\beta$ when the numerosity range changes, range switches should be costly. \citet{sengupta2017} tested this in a verbal enumeration task that alternated unpredictably between small (1--6) and large (24--34) displays. A small display after a run of large ones cost about 150~ms ($F(1,20)=13.48$, $p\approx.002$), whereas the reverse switch produced no reliable reaction-time cost ($F(1,20)=3.44$, $p=.08$) but pronounced underestimation. Reaction time recovered within one or two trials after a large-to-small switch, accuracy recovered more gradually after a small-to-large switch, and the large-to-small cost grew with the length of the preceding run.

\subsection{The gap}
The asymmetry was first predicted by \citet{sengupta2014}, from reaction times computed at a high and a low inhibition setting, and tested by \citet{sengupta2017}. In both papers the predictions came from comparing simulations at a high-inhibition setting ($\beta=0.08$--$0.11$ in 2014, $0.06$--$0.08$ in 2017) with simulations at a low-inhibition setting ($\beta\approx0.02$--$0.06$). The settings were chosen by the modellers; nothing in the model said how the system arrives at them or why the two directions should differ. \citet[p.~265]{sengupta2017} deferred the recovery dynamics to future work that would ``add a mechanism for automatic updating of $\beta$ to the model''. \citet{verma2023} proposed a selection algorithm that picks the inhibition maximising output sensitivity, and sketched a hybrid architecture in which coarse sensory cues supply an initial guess of the numerosity range; but the selection was instantaneous and noiseless, and the sensory component remained, in their words, at a conceptual stage. \citet{sengupta2014} had suggested that a summator node pooling the network's activity could modulate inhibition from within, but did not implement it. An instantaneous, noiseless selection rule cannot produce a switch cost: if the correct $\beta$ is always available, switching is free. What is needed is a controller that is incremental, noisy and of finite speed, and whose asymmetry is derived rather than assumed.

\subsection{The present work}
We (i) map the steady-state response surface of the OCOS network over inhibition and numerosity, including its trial-to-trial variability; (ii) show that the sensitivity-maximising inhibition follows an exponential ridge that sits at a roughly constant distance from the network's stability boundary, and that an analytic stability bound predicts the extent of each monotone regime; (iii) promote $\beta$ to a state variable under two-timescale control and show that its control signal is detectable in one switch direction and not the other; and (iv) fit two behavioural parameters to summary statistics of the 2017 data and compare every other feature of those data with the model, including the features it gets wrong.

\section{Model}

\subsection{The OCOS network}
We use the network of \citet{sengupta2014}. It consists of $N$ fully connected nodes, each exciting itself and inhibiting all others:
\begin{equation}
\frac{dx_i}{dt} = -x_i + \alpha F(x_i) - \beta \sum_{j\neq i} F(x_j) + I_i(t) + \eta_i(t),
\qquad
F(x)=\begin{cases}0 & x\le 0\\ \dfrac{x}{1+x} & x>0\end{cases}
\label{eq:ocos}
\end{equation}
where $\alpha$ is self-excitation, $\beta$ lateral inhibition, $I_i$ a transient input clamped at the start of the trial and $\eta_i\sim\mathcal{N}(0,\sigma^2)$. The number of nodes receiving input is the set size $n$; input nodes are drawn at random on every trial. Euler integration with $\Delta t=1$ is identical to the discrete map of \citet{sengupta2017}, because the decay term cancels the carried-forward activation. Parameters are listed in Table~\ref{tab:params}. Network size, self-excitation and noise follow \citet{sengupta2014,sengupta2017}; input amplitude and duration follow \citet{verma2023}; the total duration of 500 steps is our choice and is long enough for the readout to settle.

Because $\alpha>1$, the quiescent state of an isolated node is unstable \citep{sengupta2024lncs}: noise is amplified unless it is suppressed by inhibition. At weak inhibition, nodes that received no input are therefore recruited during the trial; at $\beta=0.012$ a single input item leaves on average \nactOne{} nodes active at steady state. Inhibition thus matters at every set size, including $n=1$.

\begin{table}[t]
\centering\small
\caption{Network and control parameters. Only $\tau_\beta$ and $\lambda$ were fitted to behavioural data (Section~\ref{sec:fitting}); the intercepts $t_0^{S},t_0^{L}$ were set so that the model reproduces the two reported range means.}
\label{tab:params}
\begin{tabular}{llll}
\toprule
Symbol & Meaning & Value & Source \\
\midrule
$N$ & number of nodes & 70 & \citet{sengupta2014,sengupta2017} \\
$\alpha$ & self-excitation & 2.2 & \citet{sengupta2014} \\
$\sigma$ & activation noise SD & 0.03 & \citet{sengupta2014} \\
$I$ & input amplitude & 1.0 & \citet{verma2023} \\
$T_{\mathrm{in}}$ & input duration (steps) & 100 & \citet{verma2023} \\
$T$ & simulation duration (steps) & 500 & this work \\
\midrule
$[\beta_{\min},\beta_{\max}]$ & controller range & [\bLo, \bHi] & this work \\
$w_\beta, w_n$ & smoothing of $s$ (sensitivity) & 0.012, 7 items & this work \\
$w_d$ & dither width for $g$ & 0.060 & this work \\
$\sigma_g$ & gradient detection floor & \sgFit & fixed \\
$\Delta t_c$ & control-cycle duration & \dtcVal{} ms & fixed \\
$\sigma_\pi$ & coarseness of range estimate (log SD) & \spriorVal & fixed \\
$\theta$ & readout-quality coefficient & \thetaVal{} ms & fixed \\
$\tau_\beta$ & controller time constant & \tauFit{} ms & fitted \\
$\lambda$ & prior relaxation per trial & \lamFit & fitted \\
$t_0^{S}, t_0^{L}$ & base latencies & \tzeroS, \tzeroL{} ms & calibrated \\
\bottomrule
\end{tabular}
\end{table}

\subsection{Readout and decoder}
The readout is the mean steady-state output,
\begin{equation}
M(\beta,n)=\frac{1}{N}\sum_{i=1}^{N}F(x_i^{\infty}).
\label{eq:readout}
\end{equation}
Earlier papers used the mean steady-state activation, counting inactive nodes as zero \citep[footnote~3]{sengupta2014}, that is, the mean of $\max(x_i,0)$. We use the mean of $F(x_i)$, a monotone saturating transform of the same quantity.\footnote{The two readouts differ in scale (at $\beta=0.15$, $n=4$: 0.043 for the rectified mean, as in Fig.~2 of \citealp{sengupta2014}, against 0.024 for Eq.~\ref{eq:readout}) but not in structure: in a control simulation they gave the same monotone supports at $\beta=0.15$, 0.04 and 0.01 to within one item and the same sensitivity-optimal inhibition for the small set (0.080). The unrectified mean $\frac1N\sum_i x_i$, which includes the negative activations of inhibited nodes, behaves differently and is not used.} Because $M$ is a statistic of a nonlinear stochastic system, it is decoded empirically: following \citet{verma2023}, the decoder $D_\beta$ inverts a linear fit to the longest monotonically increasing branch of $M(\beta,\cdot)$ and is clamped to the ends of that branch. We write $\hat n$ for the decoded estimate.

\subsection{The response surface}
We simulated Eq.~\ref{eq:ocos} for $n=1,\dots,40$ and 80 inhibition strengths $\beta\in\{0.002,0.004,\dots,0.160\}$, with 200 repetitions per cell, recording the mean readout $M(\beta,n)$ and its trial-to-trial standard deviation $S(\beta,n)$. We define the signed sensitivity
\begin{equation}
s(\beta,n)=\frac{\partial M(\beta,n)}{\partial n},
\label{eq:sens}
\end{equation}
estimated by finite differences and pooled over a neighbourhood of seven numerosities, because a controller that does not know $n$ can only estimate a local average slope. All smoothing is edge-preserving.\footnote{A first version of this analysis used zero-padded convolution, which attenuates the surface near the grid edges (to 57\% at $n=1$) and produced artefacts at the smallest set sizes. These disappear with edge-preserving smoothing; no set sizes are excluded from any analysis reported here.}

\subsection{The controller}
We promote $\beta$ from a parameter to a state variable driven by two signals on different timescales.

\paragraph{Fast feedback.} Within a trial, the system estimates the sensitivity gradient
\begin{equation}
g(\beta,n)=\frac{\partial s(\beta,n)}{\partial \beta}
\end{equation}
and ascends it. The system does not know the effect of $\beta$ analytically, so it must probe with a dither of finite amplitude, which coarse-grains the landscape along $\beta$; we therefore compute $g$ from a copy of $s$ smoothed over $w_d$. The estimate is corrupted by noise, $\hat g=g+\epsilon$, $\epsilon\sim\mathcal{N}(0,\sigma_g^2)$, and on each control cycle of duration $\Delta t_c$
\begin{equation}
\beta \leftarrow \beta + \frac{\Delta t_c}{\tau_\beta}(\beta_{\max}-\beta_{\min})\,\mathrm{sgn}(\hat g)\min(|\hat g|,1),
\label{eq:update}
\end{equation}
halting as soon as $|\hat g|<\sigma_g$. The controller stops not when $\beta$ is correct but when the evidence that $\beta$ is wrong becomes undetectable.

\paragraph{Slow feedforward.} Between trials, a coarse estimate $\tilde n$ of the numerosity just seen (log-normal around $n$ with SD $\sigma_\pi$), of the kind available early in the visual stream from density, texture and convex hull \citep{verma2023}, pulls $\beta$ a fraction $\lambda$ of the way towards the ridge value $\beta^*(\tilde n)$ (Eq.~\ref{eq:ridge} below). This implements the sensory-integration component of the hybrid architecture proposed by \citet{verma2023}, but only between trials.

\paragraph{Reaction time.} Reaction time is
\begin{equation}
\mathrm{RT}=t_0^{\{S,L\}}+\theta\,\frac{S(\beta,\hat n)}{\gamma(\beta)}+c\,\Delta t_c,
\label{eq:rt}
\end{equation}
where $t_0$ is a range-specific base latency, $\gamma(\beta)$ is the gain of the decoder, $c$ the number of control cycles, and the readout-quality term is evaluated at the decoded estimate $\hat n$ because the observer has no access to $n$. We treat $t_0$ as an intercept rather than deriving it, because the subitizing/estimation latency difference is already accounted for by the energy-based reaction-time correlate of \citet{sengupta2014,sengupta2017}, generalised in \citet{sengupta2024lncs}; within-range set-size effects on reaction time are therefore outside the scope of Eq.~\ref{eq:rt}.

\subsection{Simulation, fitting and evaluation}
\label{sec:fitting}
Synthetic observers performed 200-trial sessions with the trial structure of \citet{sengupta2017}: numerosities from $\{1,\dots,6\}$ and $\{24,26,\dots,34\}$, with run lengths governed by switch probabilities $(0.10,0.15,0.22,0.32,0.46,0.68,1.00)$, giving runs of one to seven trials. The first three trials were discarded. The intercepts $t_0^S,t_0^L$ were set so that the overall mean reaction times of the two ranges equal the reported 717 and 1156~ms.

Two parameters were fitted. $\tau_\beta$ was set so that the large-to-small reaction-time cost equals the reported 150~ms. $\lambda$ was chosen on a grid ($0.05$--$0.85$) to minimise the standardised misfit to three summaries of the 2017 data: the large-to-small cost as a function of the preceding run length (their Fig.~13), the small-to-large reaction-time cost (their Fig.~10), and the shape of accuracy recovery after a small-to-large switch (their Fig.~9, error on trials 2--4 as a fraction of the switch-trial error). The fit used its own random seeds. Apart from the two quoted values, the empirical summaries were read off the published figures and are approximate; they are listed in the accompanying code and will be replaced by values computed from the trial-level data. Everything not named above --- reaction-time recovery, the size of the accuracy costs, set-size profiles, temporal correlations --- is out of sample. We report the final model on \nMain{} new synthetic observers as mean $\pm$ SD across observers; we do not report significance tests on synthetic observers, whose $p$-values reflect only how many were simulated.

\section{Results}

\subsection{The response surface and its stability structure}

\begin{figure}[t]
\centering
\includegraphics[width=\textwidth]{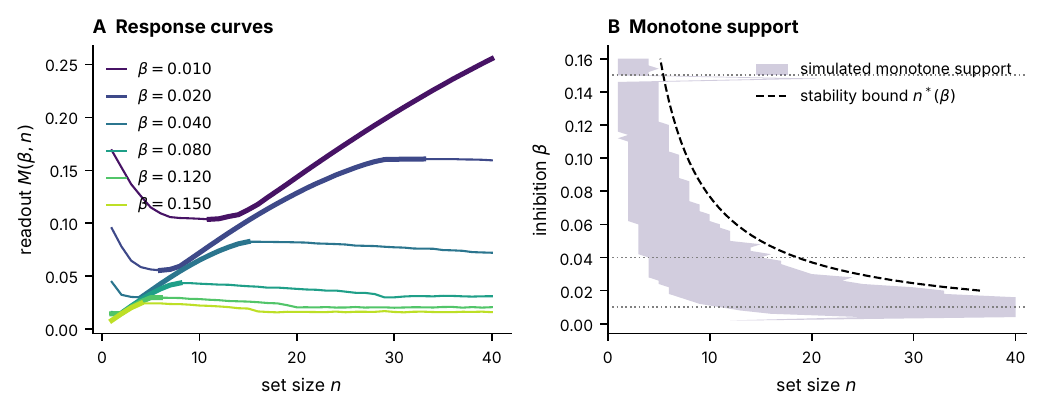}
\caption{Response curves and monotone regimes. (A) Mean readout $M(\beta,n)$ for six inhibition strengths; thick segments mark the longest monotonically increasing branch. (B) Monotone support as a function of inhibition (shaded), the analytic stability bound $n^*(\beta)$ of Eq.~\ref{eq:capacity} (dashed), and the three inhibition levels of \citet{verma2023} (dotted).}
\label{fig:surface}
\end{figure}

Figure~\ref{fig:surface}A reproduces the behaviour reported by \citet{sengupta2014} and \citet{verma2023}: at strong inhibition the readout increases only across the smallest numerosities and then saturates, whereas at weak inhibition it first decreases and only later becomes monotonic. At the three inhibition strengths of \citet{verma2023} (0.15, 0.04, 0.01) the monotone supports are \suppHiLo--\suppHiHi, \suppMidLo--\suppMidHi{} and \suppLoLo--\suppLoHi{} items, compared with their 1--4, 5--17 and 21--50. The first two agree closely; the low-inhibition regime starts earlier in our implementation, which differs in network size and input timing.

The upper edge of the monotone support is predicted analytically. A symmetric state with $n$ co-active nodes is stable against differential perturbations when $(\alpha+\beta)/(\alpha-(n-1)\beta)^2\le 1$ \citep{sengupta2024lncs}, which gives a capacity bound
\begin{equation}
n^*(\beta)=1+\frac{\alpha-\sqrt{\alpha+\beta}}{\beta}.
\label{eq:capacity}
\end{equation}
For $\beta\ge0.04$, $n^*$ lies on average \capGap{} items above the simulated edge ($r=\capR$; Fig.~\ref{fig:surface}B, dashed). The monotone regime of each inhibition strength is thus bounded by the number of nodes it can hold stably active.

\begin{figure}[t]
\centering
\includegraphics[width=\textwidth]{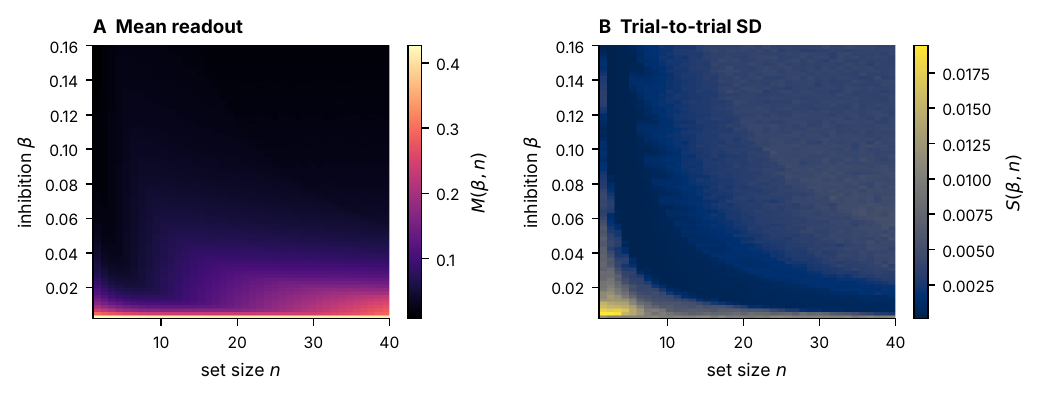}
\caption{The steady-state response surface. (A) Mean readout $M(\beta,n)$. (B) Trial-to-trial standard deviation $S(\beta,n)$.}
\label{fig:surfaceSD}
\end{figure}

The variability surface (Fig.~\ref{fig:surfaceSD}B) has not been characterised before. Variability is largest at weak inhibition and small set sizes, where noise-recruited nodes make the readout unstable from trial to trial.

\begin{figure}[t]
\centering
\includegraphics[width=\textwidth]{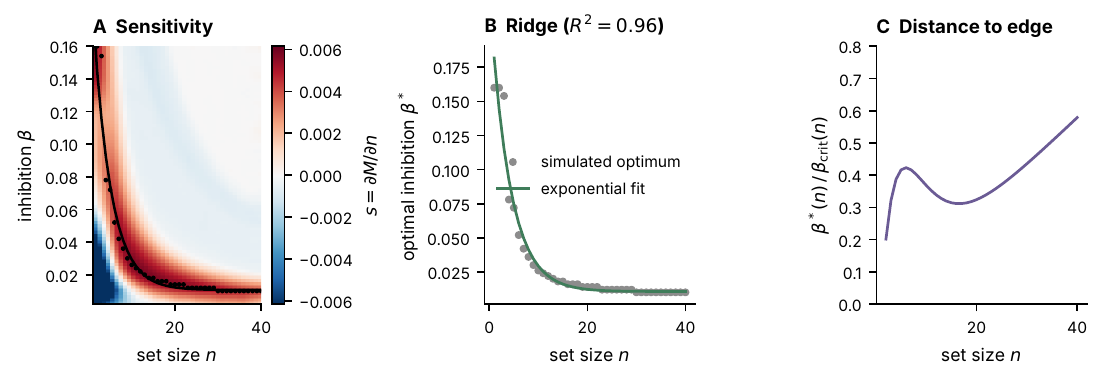}
\caption{Sensitivity and the optimal-inhibition ridge. (A) Signed sensitivity $s(\beta,n)$; blue marks a decreasing (non-monotone) readout. Dots: simulated optimum; line: fitted ridge. (B) The ridge and its exponential fit, Eq.~\ref{eq:ridge}. (C) The ridge as a fraction of the critical inhibition $\beta_{\mathrm{crit}}(n)$ of \citet{sengupta2027}.}
\label{fig:ridge}
\end{figure}

\paragraph{The optimal-inhibition ridge.}
For each numerosity we located the inhibition that maximises signed sensitivity. The ridge (Fig.~\ref{fig:ridge}) is well described by
\begin{equation}
\beta^*(n)=\ridgeA+\ridgeB\,e^{-n/\ridgeN},\qquad R^2=\ridgeRsq,
\label{eq:ridge}
\end{equation}
the functional form that \citet{verma2023} fitted, by a different route, to the inhibition strengths that minimise estimation error. Averaged over the 2017 sets, the unsmoothed sensitivity peaks at $\beta=\bstarSmallRaw$ for 1--6 items, inside the high-inhibition range assumed by \citet{sengupta2017}, and at $\beta=\bstarLargeRaw$ for 24--34 items, well below their low-inhibition range of 0.03--0.06. For $n\le2$ the sensitivity keeps increasing up to the top of our grid, so a pooled, smoothed estimate for the small set lies higher ($\beta=\bstarSmall$). If the Fisher information $s^2/S^2$ is maximised instead of $s$, the small-set optimum also moves to the top of the grid ($\beta=\bstarSmallFisher$); we follow \citet{verma2023} in using $s$.

The ridge also has a dynamical interpretation. \citet{sengupta2027} derived from the energy-function stability condition a critical inhibition $\beta_{\mathrm{crit}}(n)=(\alpha-\sqrt\alpha)/(n-1)$ beyond which a state with $n$ active nodes loses stability. The sensitivity-optimal inhibition sits at a roughly constant fraction of this boundary (Fig.~\ref{fig:ridge}C): $\beta^*/\beta_{\mathrm{crit}}=\ratioThree$ at $n=3$, $\ratioSix$ at $n=6$ and $\ratioThirty$ at $n=30$ (range \ratioMin--\ratioMax). A one-parameter $1/(n-1)$ form fits the ridge less well than the exponential ($R^2=\ridgeRsqStab$ with an added constant), so we keep Eq.~\ref{eq:ridge} as the description and read the ratio as an interpretation: the network is most sensitive at a bounded distance from its stability edge, and somewhat closer to it in the estimation range.

\subsection{Where the asymmetry comes from}

\begin{figure}[t]
\centering
\includegraphics[width=\textwidth]{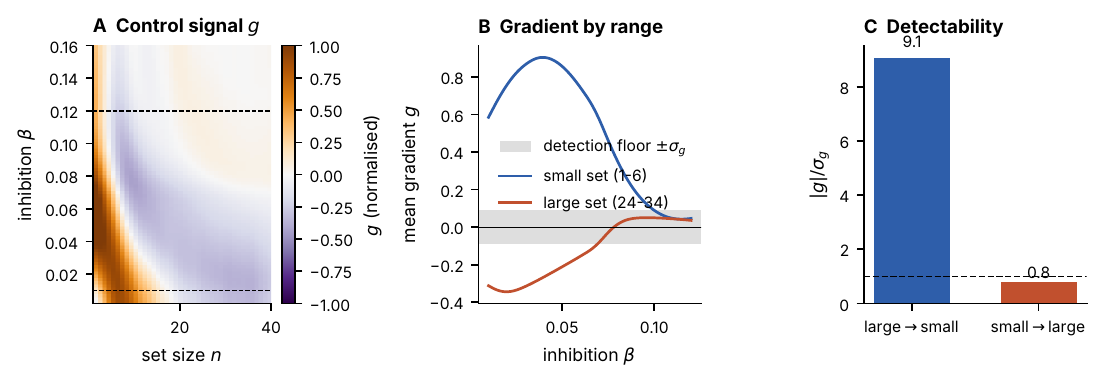}
\caption{The origin of the asymmetry. (A) Normalised control signal $g=\partial s/\partial\beta$; dashed lines bound the controller's range. (B) Mean gradient for the two numerosity sets; shading marks the detection floor $\pm\sigma_g$. (C) Gradient signal-to-noise ratio in the two switch directions.}
\label{fig:gradient}
\end{figure}

Figure~\ref{fig:gradient} shows the control signal $g$. After a run of large displays the network sits near $\beta^*$ for the large range ($\approx\trajStartLS$). A small display then falls in the non-monotone region, where sensitivity is strongly negative and rises steeply with $\beta$: the mean gradient over the low-inhibition half of the controller's range is \snrLS{} times the detection floor. After a run of small displays the network sits near $\beta\approx\trajStartSL$. A large display then saturates the readout; sensitivity is close to zero and so is its derivative, and the mean gradient over the high-inhibition half of the range is $\snrSL$ times the floor. The controller has nothing to climb.

\begin{figure}[t]
\centering
\includegraphics[width=\textwidth]{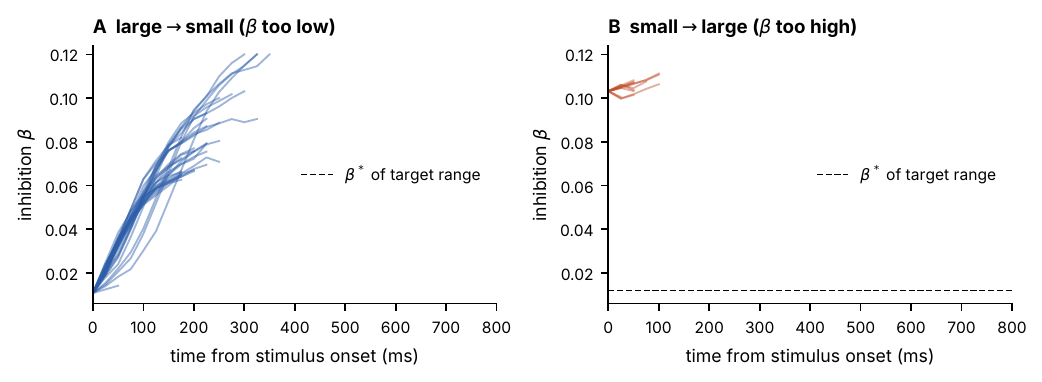}
\caption{Within-trial trajectories of $\beta$ (30 runs each). (A) From low inhibition with a small display the controller climbs for several hundred milliseconds. (B) From high inhibition with a large display it barely moves.}
\label{fig:traj}
\end{figure}

Within-trial trajectories make the consequence concrete (Fig.~\ref{fig:traj}). Starting from low inhibition with a small display, the controller climbs towards the small-range optimum over \trajCycLS{} control cycles on average. Starting from high inhibition with a large display, it stops after \trajCycSL{} cycle. The controller itself is direction-blind; the asymmetry is a property of the landscape.

\subsection{Switch costs}

\begin{figure}[t]
\centering
\includegraphics[width=0.78\textwidth]{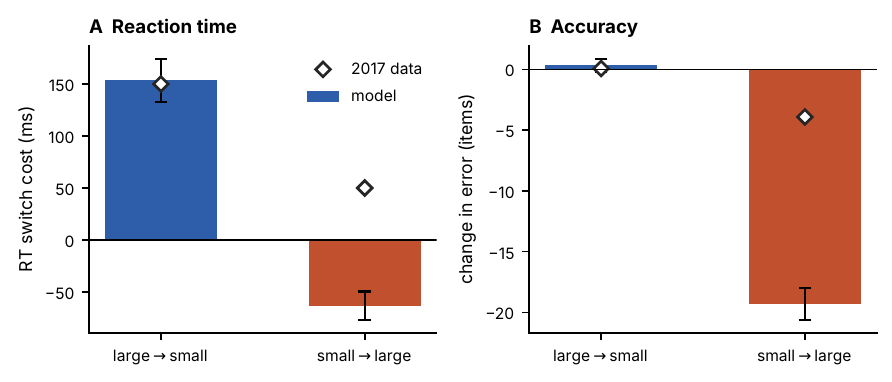}
\caption{Switch costs. Bars: model (mean $\pm$ SD over observers). Diamonds: \citet{sengupta2017}. (A) Reaction time. (B) Change in estimation error.}
\label{fig:switch}
\end{figure}

The fitted model has $\tau_\beta=\tauFit$~ms and $\lambda=\lamFit$. Table~\ref{tab:compare} and Fig.~\ref{fig:switch} compare it with the 2017 data. The large-to-small reaction-time cost is $\costLS\pm\costLSsd$~ms, as fitted. In the accuracy domain this direction costs nothing: the change in error is $\errLS\pm\errLSsd$ items (data: $\empErrLS$). The small-to-large direction produces underestimation of $\errSL\pm\errSLsd$ items, about five times the $\empErrSL$ items in the data. The small-to-large reaction-time cost is $\costSL\pm\costSLsd$~ms: switch trials are \emph{faster} than non-switch trials, whereas the data show a non-significant slowing of about \empCostSL~ms.

The negative cost has a specific origin in the model. On the switch trial itself $\beta$ is so high that the gradient is undetectable, so the controller does almost nothing and the saturated readout is decoded quickly and confidently. On the following trials the prior moves $\beta$ into the region where the large-range gradient becomes detectable, and the controller starts to work; these later, non-switch trials are slowed. The model thus predicts a \emph{delayed} slowing after a small-to-large switch, peaking on the second and third trials (Fig.~\ref{fig:recovery}A). The data do not show this pattern.

\begin{table}[t]
\centering\small
\caption{Model against the data of \citet{sengupta2017}. Model values are means over \nMain{} synthetic observers. ``Fitted'' marks quantities that entered the fitting objective (Section~\ref{sec:fitting}); the small-to-large reaction-time cost entered the objective but could not be matched by any parameter value. Empirical values other than the 150~ms cost are read off the published figures and are approximate.}
\label{tab:compare}
\begin{tabular}{lrrl}
\toprule
Quantity & 2017 data & Model & Status \\
\midrule
RT cost, large$\to$small (ms) & 150.0 & 153.3 & fitted \\
RT cost, small$\to$large (ms) & 50.0 & -63.2 & fitted \\
Error cost, large$\to$small (items) & 0.1 & 0.3 & predicted \\
Error cost, small$\to$large (items) & -3.9 & -19.3 & predicted \\
Run-length slope, large$\to$small (ms/trial) & 52.4 & 33.5 & fitted \\
RT recovery, large$\to$small: switch$-$2nd (ms) & 140.0 & 145.7 & predicted \\
Error after small$\to$large, 2nd trial / switch trial & 0.52 & 0.65 & fitted \\
Error, large$\to$small switch, $n=1$--2 (items) & 0.3 & 1.0 & predicted \\
\bottomrule
\end{tabular}

\end{table}

\subsection{Recovery and the preceding run}

\begin{figure}[t]
\centering
\includegraphics[width=0.85\textwidth]{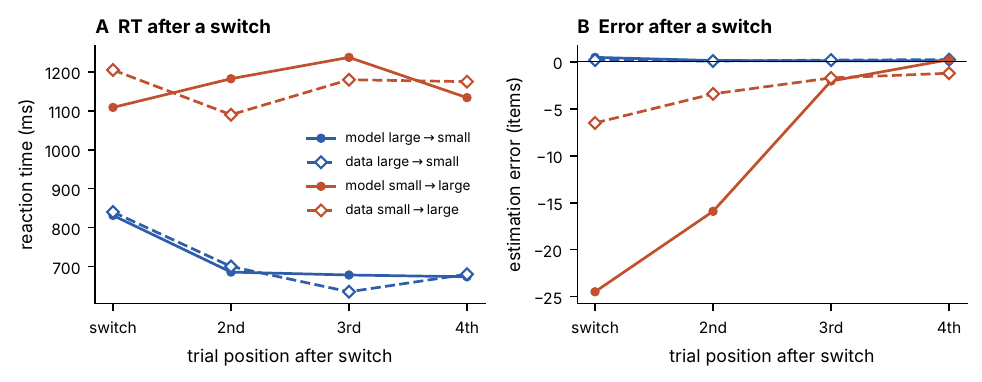}
\caption{Recovery after a switch. Solid: model; dashed with open diamonds: \citet{sengupta2017}. (A) Reaction time. (B) Estimation error.}
\label{fig:recovery}
\end{figure}

Reaction time recovers within one trial after a large-to-small switch, from \recRTone{} to \recRTtwo~ms, as in the data (840 to 700~ms; Fig.~\ref{fig:recovery}A). This was not fitted. Correction in this direction is achieved within the trial by feedback, so nothing is left to recover on the next trial.

After a small-to-large switch, estimation error recovers over three trials ($\recErrOne$, $\recErrTwo$, $\recErrThree$, $\recErrFour$ items; Fig.~\ref{fig:recovery}B), because this direction is corrected only by the between-trial prior. The shape of this recovery entered the fit; its magnitude did not, and it is too large throughout.

\begin{figure}[t]
\centering
\includegraphics[width=0.48\textwidth]{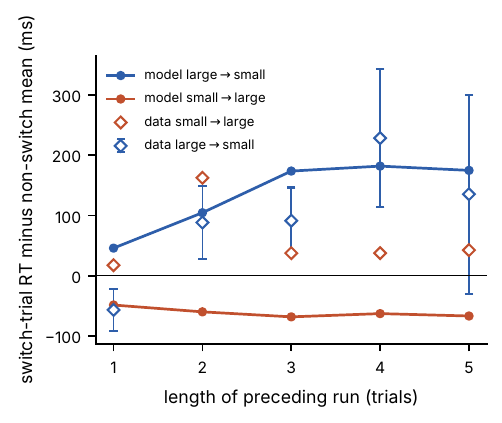}
\caption{Switch-trial reaction time relative to the non-switch mean of the target range, as a function of the length of the preceding run. Error bars on the data are approximate standard errors read from \citet{sengupta2017}.}
\label{fig:runlength}
\end{figure}

The large-to-small cost grows with the length of the preceding run (Fig.~\ref{fig:runlength}): \rlOne, \rlTwo, \rlThree, \rlFour{} and \rlFive~ms above the non-switch mean after runs of one to five trials (data: \rlEmpOne, \rlEmpTwo, \rlEmpThree, \rlEmpFour, \rlEmpFive~ms). Each trial of a run lets the prior pull $\beta$ further towards the large-range value, so the controller has further to travel on the switch trial. With $\lambda=\lamFit$ the effect saturates after about three trials; a slower prior gives a more linear profile but slower accuracy recovery, and the fit balances the two. The small-to-large cost does not depend on run length (slope $\rlSlopeSL$~ms/trial), as in the data.

\subsection{Set sizes}

\begin{figure}[t]
\centering
\includegraphics[width=\textwidth]{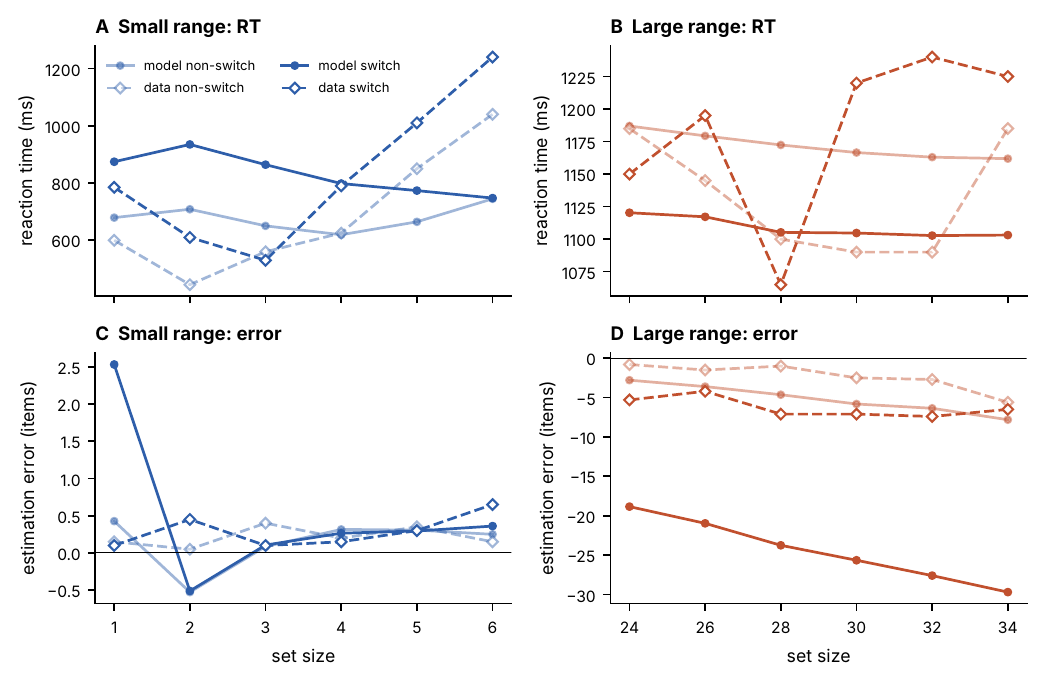}
\caption{Reaction time (top) and estimation error (bottom) by set size for non-switch (pale) and switch (dark) trials. Solid: model; dashed with open diamonds: \citet{sengupta2017}.}
\label{fig:bysize}
\end{figure}

Because no set sizes are excluded, the model can be compared with the data item by item (Fig.~\ref{fig:bysize}). In the small range, errors on large-to-small switch trials are close to zero for $n\ge2$; at $n=1$ the model overestimates slightly (mean over $n=1$--2: \errNoneTwoSwitch{} items; data 0.3). In the large range, switch-related underestimation grows with set size in the model, whereas in the data it is roughly constant at 4--7 items. Reaction time within each range varies little in the model and not in the empirical direction, because Eq.~\ref{eq:rt} contains no term for set size within a range; the steep increase from four to six items in the data is outside the present model.

\subsection{Robustness}

\begin{figure}[t]
\centering
\includegraphics[width=\textwidth]{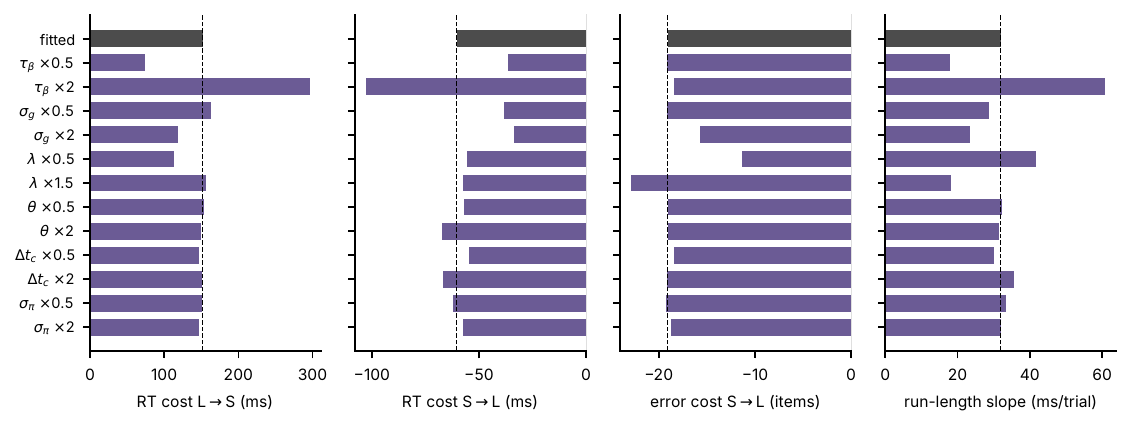}
\caption{One-at-a-time sensitivity analysis. Each row halves or doubles one parameter ($\lambda$: $\times0.5$, $\times1.5$); dashed lines mark the fitted model.}
\label{fig:sens}
\end{figure}

Figure~\ref{fig:sens} varies each behavioural parameter by a factor of two around its fitted value. The large-to-small cost scales with $\tau_\beta$ (\sensTauHalf{} and \sensTauDouble~ms for half and double) and is nearly insensitive to $\theta$ (\sensThetaHalf{} and \sensThetaDouble~ms); its magnitude is therefore a fitted quantity, not a prediction. The qualitative pattern is robust: across all variations the large-to-small accuracy cost stays within $\pm$\sensELmax{} items, the small-to-large direction always produces underestimation ($\sensESmin$ to $\sensESmax$ items), and the small-to-large reaction-time cost is always negative ($\sensSLmin$ to $\sensSLmax$~ms). The last point means that the mismatch in Table~\ref{tab:compare} is structural rather than a matter of parameter choice.

\subsection{Temporal structure of reaction times}

\citet{sengupta2027} re-analysed the 2017 reaction-time series with detrended fluctuation analysis and found exponents of 0.498 in the small range and 0.674 in the large range, with the large-range exponent correlating with the large-to-small switch cost across participants ($r\approx0.41$, $p=.063$). We applied the same analysis (windows of 20--80 trials) to the model. With series of the empirical length (about \dfaLen{} trials per range) the model gives \dfaModelSmall{} and \dfaModelLarge; with 2000-trial sessions, \dfaModelSmallLong{} and \dfaModelLargeLong. White noise of the same length gives $\dfaWhite\pm\dfaWhiteSD$, so short series bias the exponent downwards and the empirical values are best compared with this baseline rather than with 0.5. Either way, the model produces no persistence in the estimation range --- its large-range series are, if anything, anti-persistent --- and the model exponent does not track the switch cost across simulated observers ($r=\rDfaCostModel$). The controller explains the switch costs but not the long-range correlations.

\subsection{Comparison with capacity-limited accounts}
\label{sec:capacity}
Capacity-limited models explain numerosity psychophysics without a controller \citep{cheyette2024,damato2025}. Because they have no trial history, they predict no switch costs in their published form. To give them the fairest test we added the most natural history mechanism and simulated the result. We implemented the bounded-information observer of \citet{cheyette2024} exactly: a scene is a binary occupancy matrix over $M=100$ locations; on seeing a scene with $n$ objects the observer forms the belief $Q(s'\mid s)\propto P(s')\exp(-L(s,s')/T)$ that minimises a weighted loss over misses and false alarms ($\alpha=0.33$, their estimate) subject to $\mathrm{KL}(Q\Vert P)\le B$, and reports a sample from the implied distribution over numerosities. The scene prior is $P(s')=p(n')/\binom{M}{n'}$ with $p(n)\propto1/n^2$. To add history, the numerosity prior became a mixture $p_t=(1-w)\,p_{\mathrm{base}}+w\,r_t$, where $r_t$ is an exponentially weighted record of recent numerosities updated at the rate $\lambda=0.40$ fitted for the controller; $w=0$ recovers the published model. The model has no reaction-time component, so we report the \emph{information demand} of each trial: the bound needed to reach a fixed expected loss. Because the available bound grows with viewing time in this account \citep{cheyette2024}, a trial that demands more bits demands more time. With $B=\capB$ bits, small sets are represented exactly and the mean error on non-switch large sets is $\capErrNSlarge$ items.

\begin{figure}[t]
\centering
\includegraphics[width=\textwidth]{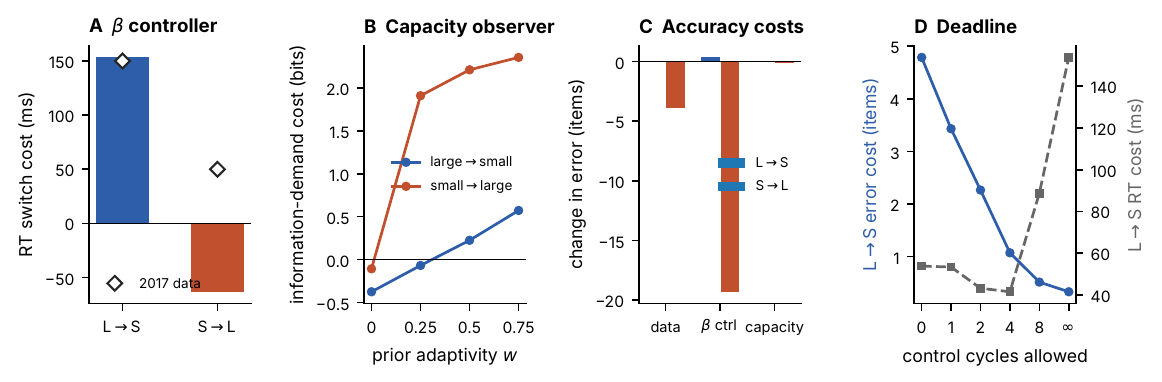}
\caption{The controller compared with a bounded-information observer \citep{cheyette2024} given a prior that tracks recent numerosities. (A) Reaction-time switch costs of the controller and the 2017 data. (B) Switch costs of the capacity observer in information demand, as a function of how strongly its prior adapts to recent history ($w=0$: published model). (C) Accuracy switch costs (blue: large$\to$small; red: small$\to$large) in the data, the controller and the capacity observer ($w=\capWmax$). (D) Prediction of the controller under a response deadline: as fewer control cycles are allowed, the large-to-small cost moves from reaction time (grey) to overestimation (blue).}
\label{fig:compare}
\end{figure}

Figure~\ref{fig:compare}B shows the result. With $w=0$ the switch costs stay within about $\pm0.4$ bits, the variation produced by the mix of set sizes on switch and non-switch trials alone. As the prior adapts to recent history, the extra demand falls on small-to-large switches (up to $+\capDemSLmax$ bits) and hardly on large-to-small switches (at most $+\capDemLSmax$ bits). Relative to each range's baseline demand (\capDemNSsmallFull{} and \capDemNSlargeFull{} bits) the two costs are similar (\capRelLS\% and \capRelSL\% at $w=\capWmax$; \robRelLShi\% and \robRelSLhi\% at $w=\robWhi$), and in absolute terms the small-to-large cost is always the larger. In no setting was the cost confined to large-to-small switches: the small-to-large cost was always positive and the larger of the two, whereas the data show a time cost only after large-to-small switches. In accuracy (Fig.~\ref{fig:compare}C) the observer matches the absence of a large-to-small cost, because small scenes are cheap enough to encode exactly under any prior, but its small-to-large underestimation is negligible ($\capErrSL$ items against $\empErrSL$ in the data). Varying the bound (45--75 bits), the adaptivity ($w$ up to 0.95) and the forgetting rate did not change this: the large-to-small demand cost stayed between $\robDemLSmin$ and \robDemLSmax{} bits, the small-to-large cost between \robDemSLmin{} and \robDemSLmax{} bits, and the small-to-large underestimation never exceeded \robErrSLabs{} items.

The reason is structural. In a capacity account the representation is computed optimally for whatever prior is in force, so a mismatched prior costs bits in proportion to how surprising the stimulus is, and small scenes are never expensive. In the controller, the cost of a mismatch depends instead on whether the network can \emph{detect} that it is mismatched, and that depends on which side of the sensitivity landscape it is on. The asymmetry of the 2017 data is a signature of the second kind of cost.

\paragraph{Two discriminating predictions.}
The accounts also make different predictions for experiments not yet run. First, under a response deadline the controller cannot finish its correction. Limiting the number of control cycles turns the large-to-small cost from time into accuracy (Fig.~\ref{fig:compare}D): with no cycles allowed, small sets after a large run are overestimated by $\dlErrZero$ items and the reaction-time cost falls to \dlRTZero~ms, against $\dlErrInf$ items and \dlRTInf~ms without a deadline. A capacity account predicts that shorter viewing time degrades all trials, and in our simulations a mismatched prior never produced overestimation of small sets. Overestimation of small sets that appears only on large-to-small switches under time pressure would favour the controller. Second, the controller separates two individual differences that a capacity account ties together. Across synthetic observers, $\tau_\beta$ predicts the large-to-small cost ($r=\disTauCost$) but only weakly predicts acuity on non-switch large trials ($r=\disTauCV$; switch cost with acuity, $r=\disCostCV$). In a capacity account, the same bound sets both acuity \citep{damato2025} and the cost of a mismatched prior: in our simulations, raising the bound from 45 to 75 bits reduced the mean error on non-switch large trials (from $\robNSlo$ to $\robNShi$ items) and the small-to-large underestimation (from \robSLlo{} to \robSLhi{} items) together. Across people, the two should therefore covary.

\subsection{Individual differences and a route to falsification}

\begin{figure}[t]
\centering
\includegraphics[width=0.85\textwidth]{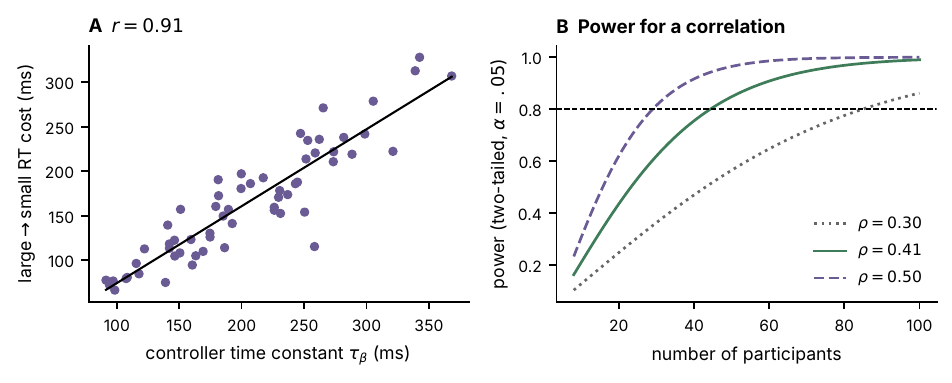}
\caption{Individual differences. (A) The controller time constant predicts the large-to-small switch cost across synthetic observers. (B) Power to detect a correlation between switch cost and a second measure, as a function of sample size.}
\label{fig:indiv}
\end{figure}

The controller introduces a natural individual-difference parameter, $\tau_\beta$. Drawing $\tau_\beta$ for 60 synthetic observers from a log-normal distribution around the fitted value, $\tau_\beta$ predicts the large-to-small cost with $r=\rTauCost$ (Fig.~\ref{fig:indiv}A; SD of the cost across observers \indCostSD~ms). The model also exposes a latent quantity that is in principle observable: the number of control cycles consumed on a switch trial. A candidate electrophysiological correlate is the parietal P3 on switch trials; this link is a hypothesis with no independent support here. The only empirical individual-difference evidence on the switch cost so far is the correlation of $r\approx0.41$ reported by \citet{sengupta2027}. Powering a study for correlations of 0.30, 0.41 and 0.50 requires \nEightyThirty, \nEightyFortyOne{} and \nEightyFifty{} participants respectively for 80\% power (Fig.~\ref{fig:indiv}B); a study of ten participants would be adequate only for very large effects.

\section{Discussion}

We set out to replace a stipulation with a mechanism. In previous treatments the inhibition appropriate to each numerosity range was chosen by the modeller \citep{sengupta2017} or by an instantaneous noiseless rule \citep{verma2023}; neither can produce a switch cost, because neither takes time. Making $\beta$ a noisy, finite-rate state variable whose control signal is derived from the network's own sensitivity surface yields the large-to-small reaction-time cost, a negligible accuracy cost in that direction, one-trial recovery of reaction time, and a cost that grows with the preceding run. Its central claim is geometric: the controller is direction-blind, and the asymmetry arises because being at too low an inhibition for a small display places the system on a steep slope, whereas being at too high an inhibition for a large display places it on a plateau where the error is invisible.

\subsection{What the model gets wrong, and what that implies}
Three features of the data are not reproduced. First, the model predicts that small-to-large switch trials are faster than non-switch trials, in every parameter setting we tried, whereas the data show a non-significant slowing. Second, the predicted underestimation is about five times too large. Third, the model does not generate the persistent temporal correlations of estimation-range reaction times \citep{sengupta2027}.

The first two failures have a common source. In the model, a large display that arrives after a small run is read out entirely by a high-inhibition network, whose decoder clamps at the top of its monotone branch (about five items), so the estimate is small and fast. Observers in the 2017 study underestimated by five to seven items, not twenty, so their estimates were not produced by a fully saturated readout. The natural remedy is the one component the present model confines to the between-trial timescale: a coarse feedforward estimate of numerosity range from density, texture or convex hull, available at stimulus onset \citep{verma2023}. If that estimate also nudged $\beta$ within the trial, before the readout is committed, small-to-large switches would start from a lower inhibition, underestimation would shrink, and some control effort --- and so a small reaction-time cost --- would appear on the switch trial itself. This extension is a direct test of the hybrid architecture: it predicts that manipulating continuous cues on a switch trial should modulate both the size of the underestimation and the small-to-large reaction-time cost.

The third failure points to a different gap. Persistent correlations require slow fluctuations that the present controller does not have: between trials, $\beta$ relaxes deterministically towards the ridge, apart from the noise in the range estimate. Slow stochastic drift in $\beta$, or the near-critical dynamics proposed by \citet{sengupta2027}, would supply them. The finding that the ridge sits at a roughly constant fraction of the critical inhibition, and closer to it in the estimation range, suggests that the two accounts can be joined: a controller that keeps the network near its sensitivity optimum also keeps it within reach of its stability edge.

\subsection{Relation to capacity-limited accounts}
The controller and the capacity-limited accounts \citep{cheyette2020,cheyette2024,damato2025} are better seen as complementary than as rivals. All of them are single-mechanism accounts. The capacity accounts explain why, at a fixed operating point, small sets are exact and large sets are approximate, why acuity improves with exposure time and differs between people, and why large sets are underestimated. They say nothing about what happens when the statistics of the input change from trial to trial. The controller says how the operating point moves, and why moving it costs time in one direction and accuracy in the other.

The two can be joined. Lateral inhibition is itself a capacity parameter: the stability bound $n^*(\beta)$ of Eq.~\ref{eq:capacity} limits how many nodes can be held active at once, so strong inhibition buys an exact code for few items at the price of saturation for many. Adjusting $\beta$ is therefore a way of reallocating a limited representational resource between individuation and summary coding, which is the trade-off that rate--distortion accounts formalise. The underestimation of large sets that \citet{damato2025} found in low-capacity networks appears in our model when a sparse, high-inhibition code meets a large display; the difference is that here it is transient and depends on the preceding trials. (The $\beta$ of a $\beta$-variational autoencoder is a Lagrange multiplier on the rate term and is unrelated to the inhibition parameter $\beta$ of this paper.) A combined model would let capacity set the noise of the readout and let the controller set the operating point; the predictions of Section~\ref{sec:capacity} say which of the two should explain a given individual difference.

Two caveats apply. We simulated the observer of \citet{cheyette2024} because its optimal representation can be computed exactly; we did not retrain the networks of \citet{damato2025}, so our conclusion for them rests on the shared rate--distortion objective, not on simulation. And the history mechanism we added is our choice; a capacity account could allocate its bound across trials in other ways. What any such extension must produce is a time cost confined to large-to-small switches with none in the opposite direction; in our simulations a prior-driven reallocation of bits always put the larger cost on small-to-large switches.

\subsection{Adaptation, serial dependence and gain control}
Numerosity adaptation is usually taken as evidence that number is a primary visual attribute, on the grounds that adaptability is a hallmark of primary attributes \citep{burr2008,anobile2016}. The present model offers a different reading, already suggested by \citet{verma2023}: an aftereffect can reflect the state of a control parameter rather than the fatigue of a feature detector. On this view, a run of large displays leaves $\beta$ low, and the next small display is processed by a network tuned for the wrong range. The competing view deserves weight. Adaptation may act on texture density rather than number \citep{durgin1995}; adaptation to size also changes perceived numerosity \citep{zimmermann2016}; and adaptation follows perceived rather than physical numerosity \citep{fornaciai2016}. A control account is compatible with the last of these, since the prior in our model is driven by an estimate of numerosity, not by the stimulus. It is also compatible with evidence that adaptation to a high numerosity changes the pattern of activity from which numerosities of 20--80 dots can be decoded in the intraparietal sulcus, so that classifiers trained before adaptation fail after it \citep{castaldi2016}; changing $\beta$ likewise changes the mapping from numerosity to readout.

Serial dependence is closely related. The preceding trial biases numerosity estimates \citep{cicchini2014,fornaciai2018jov}, and the bias arises even when the preceding stimulus required no response \citep{fornaciai2018ps}. \citet{cicchini2014} offered a Bayesian account. Our feedforward prior is a coarse estimate of range and could be cast in the same terms, but there is a genuine difference: a Bayesian prior acts on the estimate, whereas $\beta$ acts on the gain of the encoding stage. Only the latter predicts that the consequences of the previous trial should be asymmetric, costing time in one direction and accuracy in the other.

\subsection{Relation to task switching}
The costs modelled here are not task-switching costs in the usual sense: the task never changes, only the numerosity range \citep{sengupta2017}. Accounts based on competing task sets \citep{gilbert2002} would not naturally predict that one direction of switch costs time while the other costs accuracy. Here the dissociation follows from one parameter and the geometry of the surface it moves on.

\subsection{Developmental and clinical implications}
If $\beta$ is a controlled variable, the rate $\tau_\beta$ at which a person retunes it is a candidate individual-difference measure. Developmental dyscalculia, a specific disorder of number learning with an estimated prevalence of about 5--7\% \citep{butterworth2011}, is associated with impaired numerical acuity \citep{piazza2010}, and acuity relates to mathematics achievement in typically developing children \citep{halberda2008}. A mechanistically interpretable parameter would say which computation differs, which a composite test score cannot. Rate--distortion accounts locate the deficit in encoding capacity \citep{damato2025}; the controller offers a second candidate, a slow $\tau_\beta$. The two are distinguishable: low capacity should impair acuity on every trial, whereas a slow controller should produce large switch costs with only modestly impaired acuity on non-switch trials. The architecture also makes a cross-domain prediction: because the same network has been applied to visual short-term memory \citep{knops2014}, perceptual averaging \citep{sengupta2024his} and time perception \citep{sengupta2024icaccs}, a slow controller should show itself in all of these domains in the same individual. We stress the inferential gap: a correlation between $\tau_\beta$ and arithmetic attainment would not show that inhibition control is causally involved, and the individual-difference claim must first survive a direct test.

\subsection{Limitations}
Four limitations deserve emphasis. First, the empirical comparison uses summary values read from published figures; it should be repeated on the trial-level data, which would also allow $\tau_\beta$ and $\lambda$ to be fitted per participant. Second, the reaction-time model contains two intercepts and no within-range set-size term; a fully generative account would derive both from the energy-based correlate \citep{sengupta2014,sengupta2024lncs}. Third, the controller's smoothing widths and operating range are modelling choices, not measured quantities. Fourth, the link between control cycles and the P3 is a hypothesis, and the companion protocol that tests it may fail. Fifth, our comparison with capacity-limited accounts uses one capacity model, extended by us with one history mechanism (Section~\ref{sec:capacity}).

\subsection{Outlook}
The model turns the switch-cost asymmetry from an assumption into a consequence of the network's sensitivity landscape, and in doing so it identifies, by its failures, the component that a complete account still needs: a within-trial feedforward estimate of numerosity range. That component, and the slow fluctuations that would produce long-range correlations, are the next steps. Both make predictions that can be tested with the paradigm of \citet{sengupta2017}.

\section*{Data and code availability}
All simulation, analysis and figure-generation code accompanies this manuscript: \texttt{ocos\_core.py} (network), \texttt{build\_grid.py} (response surface), \texttt{beta\_model.py} (controller, decoder, trial sequences), \texttt{fit.py} (parameter fitting), \texttt{predictions.py} (deadline and individual-difference predictions), \texttt{capacity\_model.py} and \texttt{run\_capacity.py} (the bounded-information observer), \texttt{run\_all.py} (all analyses and figures; it also writes every number in this manuscript to \texttt{numbers.tex}) and \texttt{check\_pipeline.py} (sanity checks). The empirical summary values used for comparison are in \texttt{empirical\_2017.json}. Requirements: Python 3.10+, NumPy, SciPy, pandas, Matplotlib.

\section*{Author contributions}
M.B. implemented the simulations, performed the analyses, produced the figures and wrote the first draft. R.S. conceived the study, designed the control architecture and revised the manuscript. Both authors approved the final version.

\section*{Acknowledgements}
We thank members of the Computational Cognition Laboratory at Krea University for discussion.

\bibliographystyle{apalike}
\bibliography{refs}

\end{document}